\documentclass[a4paper, 10pt, twocolumn]{article} 
\usepackage[british]{babel}
\usepackage{microtype}
\usepackage{amsmath,amsfonts,amsthm}
\usepackage[svgnames,table]{xcolor}
\definecolor{GammaDarkGreen}{rgb}{0.113,0.278,0.2745}
\definecolor{GammaCharcoal}{rgb}{0.0706, 0.0706, 0.0706}
\definecolor{GammaRed}{HTML}{B71325}
\definecolor{GammaGreen}{HTML}{004846}
\usepackage{booktabs}
\usepackage{lastpage}
\usepackage{graphicx}
\usepackage{enumitem}
\setlist{leftmargin=*,itemsep=0.4ex,parsep=0ex,topsep=0.8ex,partopsep=0ex}
\setlist[itemize]{label=\color{GammaRed}$\triangleright$}
\usepackage{sectsty}
\chapterfont{\normalfont\Large\color{GammaRed}}
\sectionfont{\normalfont\Large\color{GammaRed}}
\subsectionfont{\normalfont\large\color{GammaCharcoal}}
\subsubsectionfont{\normalfont\normalsize\color{GammaGreen}}

\usepackage{subfig}

\usepackage{caption}
\DeclareCaptionLabelFormat{abbrevfig}{\color{GammaRed}Fig.\ #2}
\DeclareCaptionLabelFormat{abbrevtab}{\color{GammaRed}Tab.\ #2}
\usepackage[pdftex]{hyperref}
\pdftrailerid{}
\hypersetup{colorlinks=true,linkcolor=GammaDarkGreen,citecolor=GammaDarkGreen,filecolor=GammaDarkGreen,urlcolor=GammaDarkGreen}

\addto\extrasenglish{%
}

\usepackage{geometry}
\usepackage[utf8]{inputenc}
\usepackage[T1]{fontenc}
\IfFileExists{nimbusmononarrow.sty}{\usepackage{nimbusmononarrow}}{}
\usepackage{tgheros}
\usepackage{sansmath}
\usepackage{fancyhdr}
\usepackage{titling}

\newcommand{\authorstyle}[1]{{\large\color{GammaCharcoal}#1}}
\newcommand{\institution}[1]{{\footnotesize\itshape\color{GammaDarkGreen}#1\/}}
\newcommand{\onbehalf}[1]{{\large\color{GammaCharcoal}#1}}

\pretitle{%
    \noindent
    \begin{minipage}[t]{0.63\textwidth}\vspace{20pt}
        \LARGE\color{GammaRed}
}

\posttitle{%
    \end{minipage}%
    \hfill
    \begin{minipage}[t]{0.33\textwidth}\vspace{-50pt}
        \raggedleft
        \includegraphics[width=\linewidth]{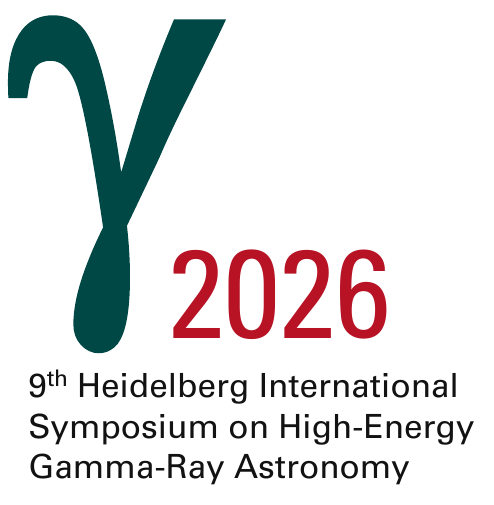}
    \end{minipage}%
}

\preauthor{\color{GammaDarkGreen}}
\postauthor{}
\predate{\begin{flushleft}\large\color{GammaRed}}
\postdate{\par\end{flushleft}}

\usepackage{lettrine}
\usepackage{xstring}
\newcommand{\initial}[1]{\lettrine[lines=2,findent=4pt,nindent=0pt]{\color{GammaRed}\emph{#1}}{}}
\newcommand{\lettrineabstract}[1]{\StrLeft{#1}{1}[\firstletter]\initial{\firstletter}\emph{{\StrGobbleLeft{#1}{1}}}}

\usepackage[backend=bibtex,style=numeric-comp,sorting=none,giveninits=true,citestyle=numeric]{biblatex}
\usepackage[autostyle=true]{csquotes}

\usepackage{lipsum}  
\usepackage{color}

\title{
Projected performance of the upgraded prototype Schwarzschild-Couder \\ 
Telescope
}

\author{
	\authorstyle{M.~Escobar~Godoy\textcolor{GammaDarkGreen}{\textsuperscript{1}} \onbehalf{on behalf of the CTAO SCT Project}}
	\newline\newline
    {\footnotesize
        \textsuperscript{\color{GammaDarkGreen}1}\institution{Santa Cruz Institute for Particle Physics and Department of Physics University of California, Santa Cruz, Santa Cruz, California, USA}
        \textsuperscript{\color{GammaDarkGreen}1}
    }\\
}

\date{\today}
\newcommand{\website}{\href{https://plan.events.mpg.de/event/543/}{Proceedings of the 9th Heidelberg Gamma-Ray Symposium}} 

\begin{document}
\sansmath\maketitle
\thispagestyle{fancy}

\lettrineabstract{The Schwarzschild-Couder Telescope (SCT) is a medium-sized telescope candidate for the Cherenkov Telescope Array Observatory (CTAO) featuring novel dual-mirror optics and a finely pixelated silicon photomultiplier (SiPM) camera. The prototype SCT (pSCT) with a 9.7 meter diameter primary mirror was inaugurated in 2019 at the Fred Lawrence Whipple Observatory in southern Arizona and detected the Crab Nebula with a partially instrumented camera with 1,536 pixels. Currently, the pSCT camera is being upgraded with improved camera electronics and achieved first light in April 2026 with a partially instrumented focal plane. The fully instrumented camera will have an 8° field of view and a total number of 11,328 pixels. In this proceeding, we present preliminary results on instrument response functions and performance metrics of the fully instrumented pSCT using Monte Carlo simulations analyzed using ctapipe, the official Python framework for CTAO data processing.}

\section{Introduction}
Ground-based astronomical observations in the very-high-energy (VHE) gamma-ray band and above ($E_{\gamma}>50$ GeV) employ the imaging atmospheric Cherenkov technique. The Cherenkov Telescope Array Observatory is an observatory currently under development and construction which will observe the gamma-ray sky with improved sensitivity, angular, and energy resolution relative to the current generation of ground-based gamma-ray observatories. It will consist of two large arrays in the northern and southern hemisphere featuring multiple telescope designs intended to cover an energy range from 10 GeV to 300 TeV. 

\begin{figure}
    \centering
    \includegraphics[width=8.35cm]{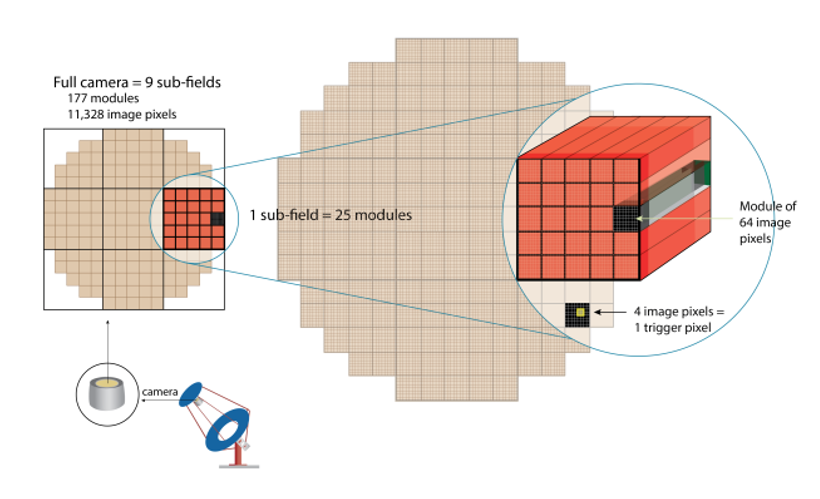}
    \caption{The pSCT camera design features a modular design based on SiPM pixels. The full camera will be composed of 177 modules, where each module is composed of 64 image pixels comprising a total of 11,328 image pixels.}
    \label{fig:psct_cam_design}
\end{figure}

The Schwarzschild-Couder Telescope is a candidate medium-sized telescope for the CTAO southern site. The dual-mirror Schwarzschild-Couder design addresses the issue of off-axis comatic aberrations over a wide field-of-view. In turn this allows a densely pixelated camera at the focal plane. The prototype Schwarzschild-Couder telescope (pSCT) located at the Fred Lawrence Whipple Observatory in southern Arizona was inaugurated in 2019. It consists of a 9.7 m diameter primary mirror and a 5.4 m diameter secondary mirror. It is co-located with the Very Energetic Radiation Imaging Telescope Array System (VERITAS) and successfully detected the Crab Nebula in 2020 with a partially instrumented camera consisting of 1,536 silicon-photomultiplier (SiPM) image pixels. The SiPM image pixels are square and  view a 0.067° $\times$ 0.067° region of the sky. The fully instrumented camera will feature 11,328 SiPM pixels and will have an 8° field of view. The camera design can be seen in figure \ref{fig:psct_cam_design}.

\section{Monte Carlo Simulations}
In order to characterize the pSCT performance and develop the analysis chain, detailed Monte Carlo simulations of shower development through the atmosphere and the telescope response are required. The two software programs used for event production, \texttt{CORSIKA} and \texttt{sim\_telarray}, are presented below. 
\subsection{CORSIKA}
\texttt{CORSIKA v7.6400} \cite{1998cmcc.book.....H} is used to simulate the electromagnetic and hadronic shower development and Cherenkov light emission in the atmosphere. In order to develop the analysis chain, gamma ray, proton and electron initiated showers are simulated. All particle types are simulated following an isotropic angular distribution centered at 20° zenith and 180° azimuth up to a 5° offset angle and a differential energy spectrum $dN/dE \ \propto \ E^{-2}$ from 100 GeV to 200 TeV. In order to increase the number of triggered events, each generated shower is reused 20 times by randomly moving the telescope about the shower central axis up to a radius of 833 m.   
An extra gamma-ray sample resembling a point-like source is simulated to test the pSCT on-axis performance following the aforementioned differential energy spectrum, energy limits, and shower reuse number of 10. The total number of showers generated for the different particle types can be viewed in table \ref{tab:shower_num_table}.

\begin{table}[h]
    \centering
    \begin{tabular}{|p{2cm}|p{2cm}|p{2cm}|}
        \hline
        \rowcolor{lightgray}
        \small{\textbf{Particle type}} & \small{\textbf{$N_{showers} \cdot n_{reuse}$}} & \small{\textbf{Total showers}} \\
        \hline \hline
        on-axis gamma rays & $1\times10^6 \cdot 10$ & $1\times10^7$ \\
        \hline
        diffuse gamma rays & $3.5\times10^6 \cdot 20$ & $7\times10^7$ \\
        \hline
        protons & $1.5  \times10^6 \cdot 20$ & $3\times10^7$ \\
        \hline
        electrons & $1\times10^6 \cdot 20$ & $2\times10^7$ \\
        \hline
    \end{tabular}
    \caption{Breakdown of the number of simulated showers per particle type.}
    \label{tab:shower_num_table}
\end{table}

\subsection{sim\_telarray}
To simulate the telescope response we use \texttt{sim\_telarray} v2024-02-05 \cite{bernlohr2008simulation}. \texttt{sim\_telarray} simulates the reflection of the Cherenkov light by the mirror dishes and its detection at the camera. It accounts for a 3D model of the mirrors, camera, and elements of the support-structure including the mirrors' reflectivity and shadowing by the telescope structure. It also incorporates the photodetector efficiency and response, night sky background (NSB) and atmospheric effects on the light propagation. These parameters can be configured and have all been tuned to match the pSCT. The average NSB rate assumed is 60 MHz per pixel.  

\section{pSCT analysis with ctapipe}
\subsection{Waveform calibration and image extraction}
The analysis of the pSCT simulated data uses \texttt{ctapipe v0.31.0} \cite{ctapipe-icrc-2023}, the prototype low-level data processing software for the CTAO. The first step in the analysis is the calibration of raw waveforms. The typical procedure for waveform calibration involves the subtraction of the pedestal (a baseline response in the absence of signal) and applying a gain correction. The calibration of simulated waveforms is straightforward since the pedestal and gain information is stored in the \texttt{sim\_telarray} output. 

Following calibration, the integrated charge is obtained by summing the waveform samples within a 7-sample window starting 3 samples before the local peak where each sample corresponds to a 1 nanosecond sampling time. The timing of the sample associated with the local peak is returned from this process as well. The final result are images composed of 11,328 pixels containing charge and timing information in units of photoelectrons (pe) and nanoseconds respectively.  

\subsection{Image cleaning and parameterization}
After image extraction, images need to be cleaned and parameterized. The \texttt{tailcuts\_clean} image cleaning method is employed for the pSCT. It consists of using a two-pass method where in the first pass, pixels with a charge threshold higher than 4.5 pe called \textit{picture} threshold are kept only if at least two of their neighboring pixels also exceed this threshold. In the second pass, neighboring pixels above a \textit{boundary} threshold of 3.5 pe are kept if they are adjacent to at least one picture pixel. The images are then parameterized using an implementation of the Hillas \cite{1985ICRC....3..445H} method.

\subsection{Cleaning algorithm benchmarking}
To determine the best cleaning parameters, we minimize the quantity $\theta_{68}/\sqrt{N_{frac}}$ with respect to the combination of the cleaning parameters used. $\theta_{68}$ is defined as the 68\% containment of the angular separation between the true and reconstructed gamma-ray directions (otherwise called the angular resolution) and $N_{frac}$ is the ratio of reconstructed events to triggered events. With higher cleaning charge thresholds, $\theta_{68}$ will improve as the reconstructed events are more energetic and better resolved by the pSCT. However, it pushes the energy threshold higher and the sensitivity is penalized particularly towards lower energies. To account for this effect, we weight $\theta_{68}$ by $\sqrt{N_{frac}}$. 

\begin{figure}[h]
    \centering
    \includegraphics[width=8.35cm]{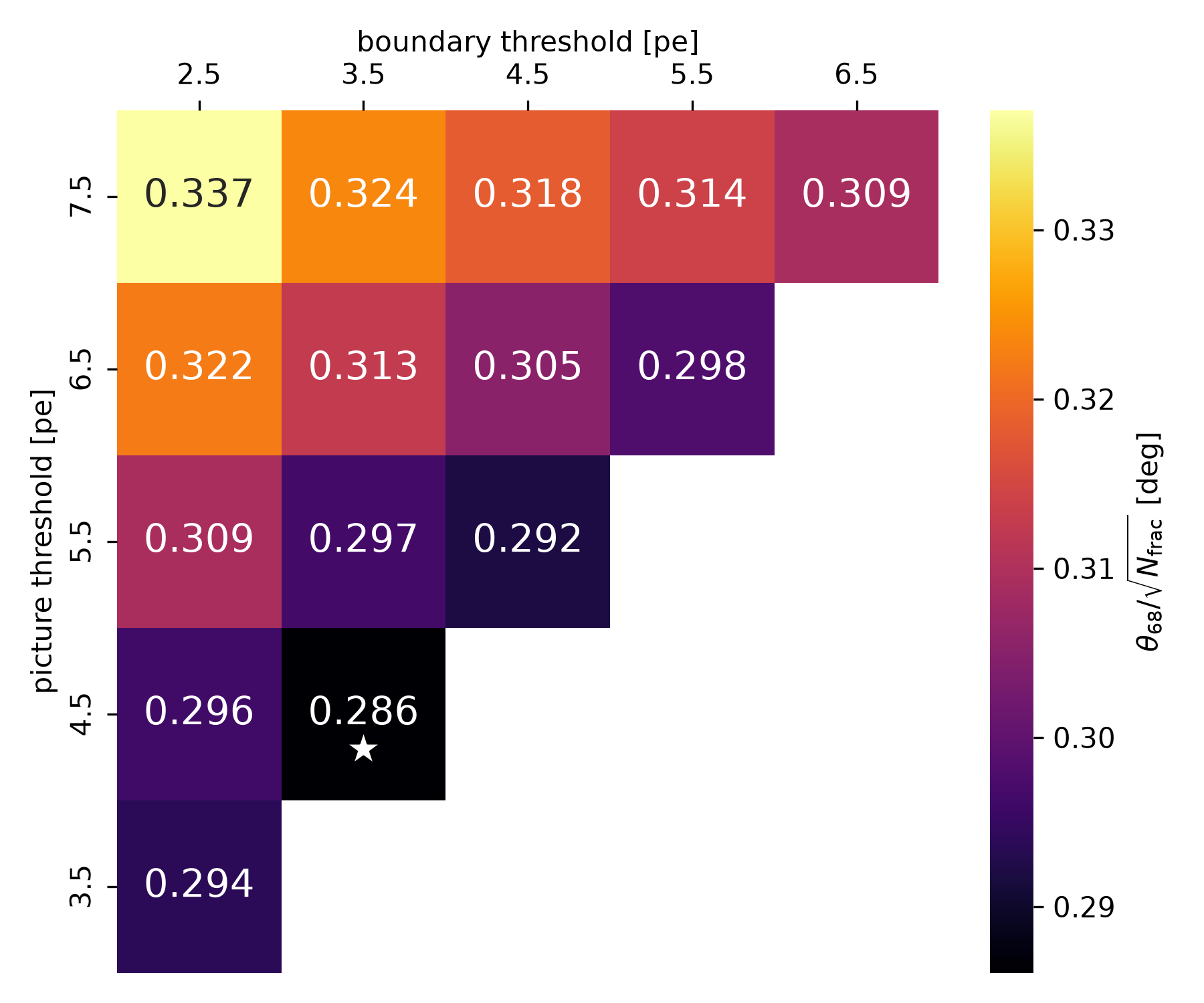}
    \caption{$\theta_{68}/\sqrt{N_{frac}}$ as a function of \texttt{picture} and \texttt{boundary} threshold \texttt{tailcuts\_clean } parameters with a 2 neighbor pixel requirement. The white star denotes the optimal cleaning parameters as determined by our benchmark.}
    \label{fig:psct_cleaning_benchmarks}
\end{figure}

We use this method to determine the best \texttt{tailcuts\_clean} parameters for the pSCT although we note this benchmark can be used for other cleaning algorithms. The results are shown in figure \ref{fig:psct_cleaning_benchmarks}. In order to retrieve $\theta_{68}$, the monoscopic reconstruction of the gamma-ray position is done via machine learning models evaluated for the different cleaning parameters using a small training and separate testing gamma-ray sample ($\sim$100,000 total triggered events) to speed up the process. The full event reconstruction chain is described in section 3.4.  

\subsection{Event reconstruction}
\begin{figure}[h]
    \centering
    \includegraphics[width=8cm]{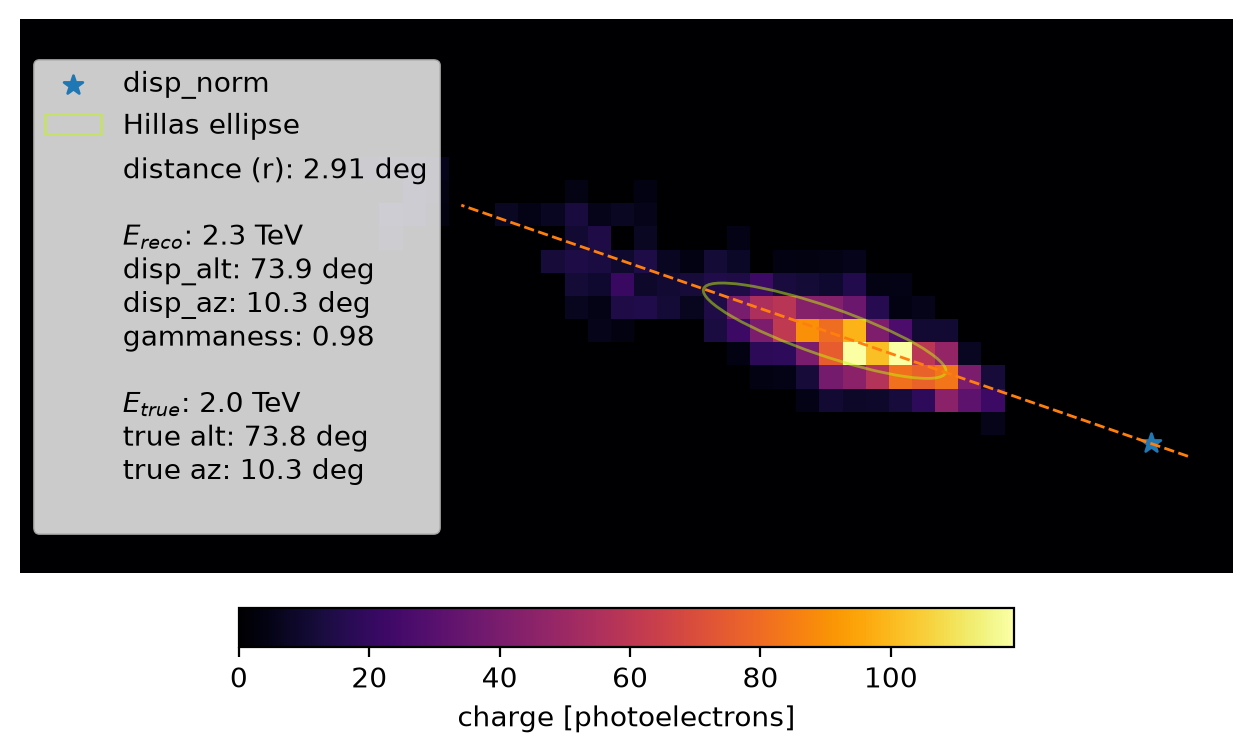}
    \caption{Example reconstructed off-axis simulated gamma ray with \texttt{ctapipe}.}
    \label{fig:psct_reco_image}
\end{figure}

\texttt{ctapipe} provides tools to perform the event direction and energy reconstruction, and event classification by training and applying machine learning models provided by \texttt{scikit-learn} \cite{1953048.2078195}. An example reconstructed gamma-ray event is shown in figure \ref{fig:psct_reco_image}. 

\begin{figure}[h]
    \centering
    \includegraphics[width=1\linewidth]{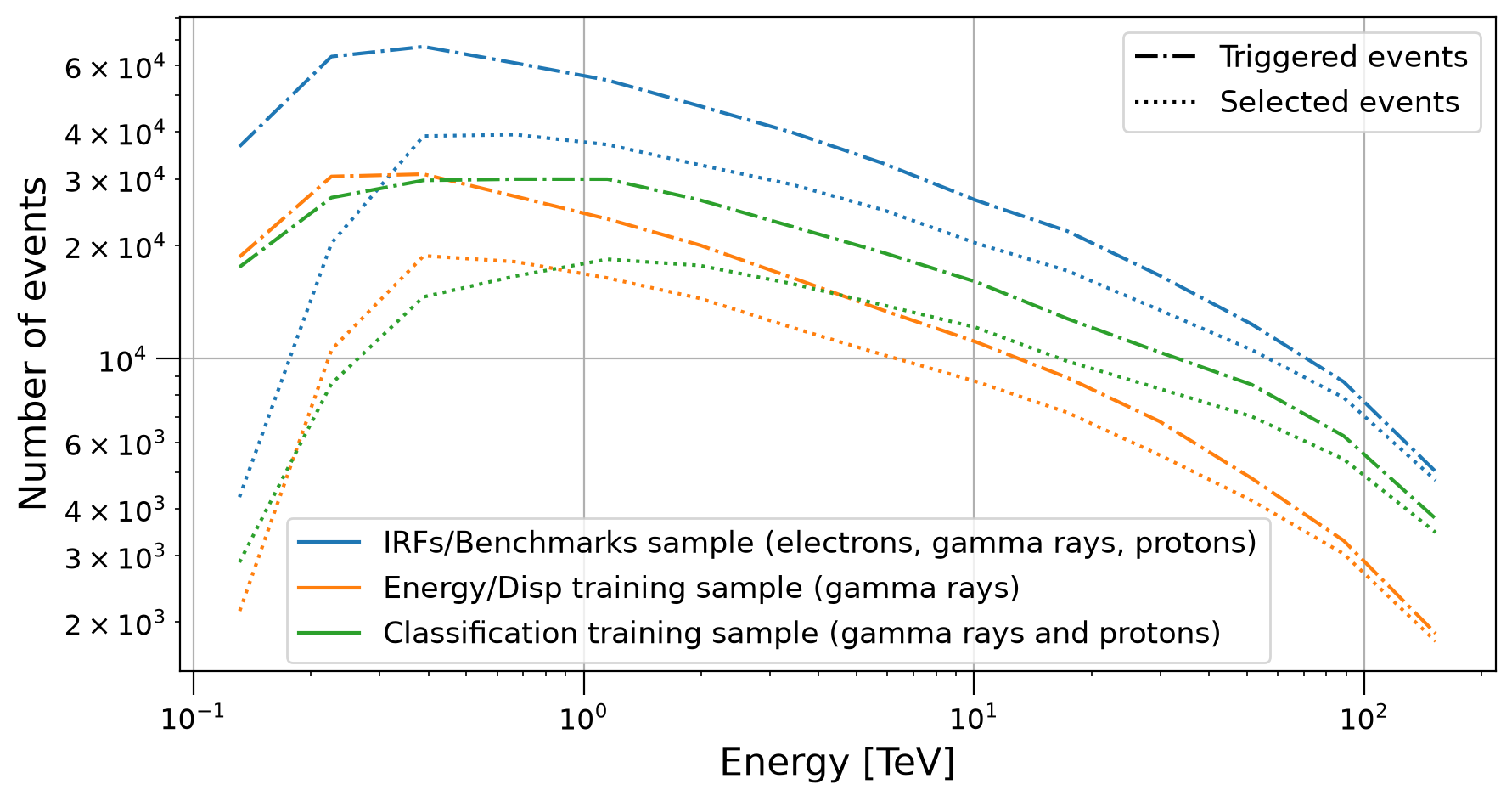}
    \caption{Number of triggered and selected events for the different tasks in \textit{ctapipe}.}
    \label{fig:events_for_different_tasks}
\end{figure}

To reconstruct the event's direction an implementation of the \textit{disp} \cite{LESSARD20011} method is used. We use a random forest regressor and classifier to reconstruct the \textit{disp} parameters and from these retrieve the event's incident direction (altitude and azimuth). 
The energy reconstruction is performed by training a random forest regressor that predicts the energy in teraelectronvolts. 
To perform the gamma-hadron classification, a second random forest classifier is trained. The classifier predicts a \textit{gammaness} score which is a value from 0 to 1 where values closer to 1 indicate a more gamma-ray like event. 
The number of events selected for training the different models can be seen in figure \ref{fig:events_for_different_tasks}.
The training features and the hyperparameters for the different models are largely based on the LST-1 source-independent analysis reported in \cite{Abe_2023}. 

\subsection{Instrument Response Functions}

\begin{figure}[h]
    \centering
    \includegraphics[width=1\linewidth]{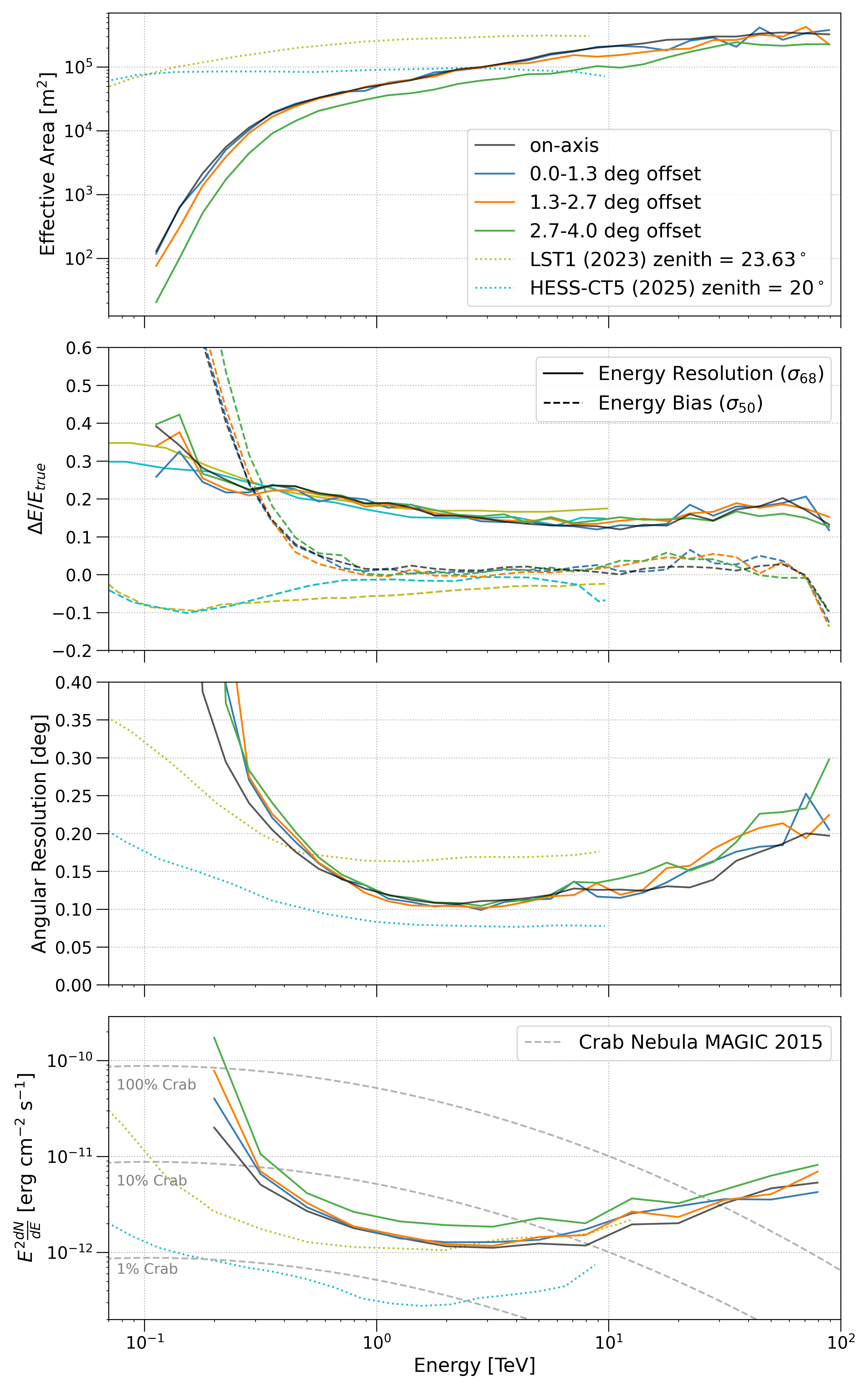}
    \caption{From top to bottom, the effective area, energy bias and energy resolution, angular resolution and differential sensitivity. The LST-1 results are from the \texttt{src-independent} analysis reported in \cite{Abe_2023}. The HESS-CT5 results are from the \texttt{TIME4D\_8} analysis reported in \cite{celic2025novel}. The Crab spectrum is taken from \cite{ALEKSIC201530}.}
    \label{fig:psct_irfs}
\end{figure}

Once the models have been trained, they can be applied to a test sample to assess the pSCT performance via instrument response functions (IRFs) as a function of energy and pointing offset. \texttt{ctapipe} provides tools to compute IRFs using the \texttt{pyirf} \cite{pyirf-icrc-2023} package. The IRFs have an energy dependent $\theta$ cut (excluding the angular resolution) as well as a cut on \textit{gammaness}. The pSCT off-axis IRFs are binned in 3 offset angle bins. To reduce statistical fluctuations and quantify uncertainties, the IRFs are obtained by averaging the results of 5 trials. In each trial, events are randomly sampled for each stage of the analysis (random forest model training, cut optimization, and IRF generation). The IRFs are presented in figure \ref{fig:psct_irfs}.

The effective area is defined as the ratio of reconstructed gamma rays after selection cuts over the total number of simulated gamma rays times the area over which events are simulated. 

The energy bias is presented as the median of the relative difference $(E_{reco}-E_{true})/E_{true} = \Delta E/E_{true}$. The energy resolution is defined as the 68th percentile of $|\Delta E/E_{true}|$.

The angular resolution is defined as the 68th percentile of the angular separation between the true and reconstructed gamma-ray directions. The pSCT is able to achieve an angular resolution of 
$\sim$ 0.10° at best across different offset angles. We note the angular resolution degrades with increasing energy past $10$ TeV. This will be investigated in the future.  

The differential sensitivity is defined as the minimum flux
detectable with a 5 sigma detection for a point source and at least 10 photons in each energy bin in 50 hours. For the pSCT differential sensitivity, we use 5 energy bins per decade.

The IRFs for LST-1 and HESS-CT5 are also presented. Although these telescopes are optimized for different energy ranges, they provide a benchmark for comparing the monoscopic performance of the pSCT. In particular, the off-axis performance of the pSCT is stable across the different offset angle bins and it is comparable to the on-axis performance showing very minor degradation. 

\section{Simulations of Crab observations with the pSCT IRFs}

\begin{figure}[h]
    \centering
    \includegraphics[width=1\linewidth]{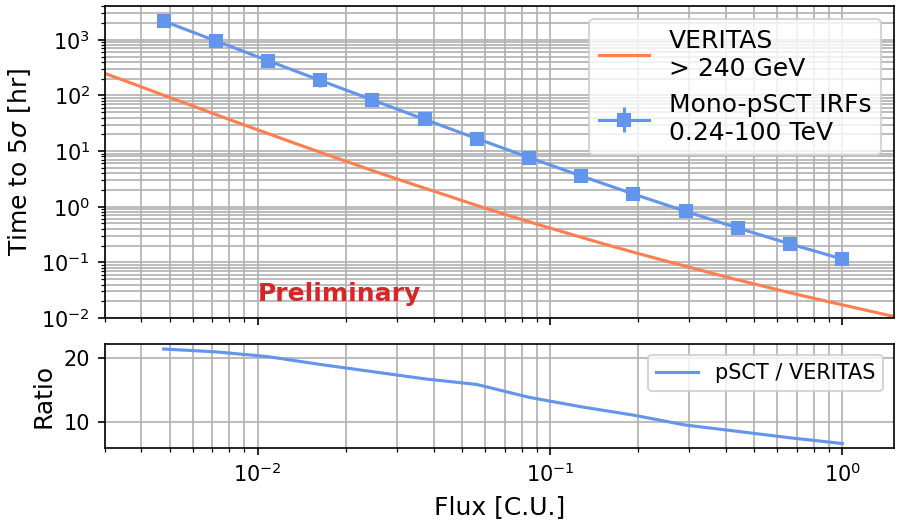}
    \caption{Observation time vs source strength for a 5 $\sigma$ detection. The VERITAS results are from \cite{2015ICRC...34..771P}.}
    \label{fig:time_to_5_sigma_vs_crab_flux}
\end{figure}

Using the pSCT IRFs, with \texttt{gammapy} \cite{donath2023gammapy,gammapy_team_2026_20432079}, we simulate a Crab-like spectrum at different brightness to gain insight into the observing time required for a significant pSCT detection. The results are shown in figure \ref{fig:time_to_5_sigma_vs_crab_flux}. VERITAS results are also shown for comparison. From these results, the pSCT would detect a 1 Crab source in $\sim$15 minutes. As expected the pSCT is not as sensitive as VERITAS which has the advantage of stereoscopic reconstruction. 

\section{Conclusion}
The IRFs derived from pSCT simulations confirm its excellent performance across the full 8° field of view. While the choice of the training features is largely based on an LST-1 analysis, they are features based on correlations and predictive power to reconstruct event properties. No optimization has been done on the pSCT random forest models. In the future, the models can be optimized for a pSCT-specific analysis and yield improved event reconstruction. The pSCT camera is currently undergoing an upgrade, and it is expected to be fully instrumented by the second quarter of 2027. The most promising science cases include observations of poorly localized sources like transient events, extended sources, and sources with hard spectra.

\printbibliography[title={References}]

\clearpage
\onecolumn
\section*{Full Author List: the CTAO SCT Project}
\scriptsize
\noindent
\vskip1cm

C.~Aramo$^{1}$,
W.~Benbow$^{2}$,
E.~Bissaldi$^{3,4}$
D.~Cerasole$^{3,4}$
Z.~Curtis-Ginsberg$^{5}$
L.~Di~Venere$^{4}$
M.~Errando$^{6}$
D.~Elenterio$^{3,4}$
M.~Escobar~Godoy$^{7}$
Q.~Feng$^{8}$
S.~M.~Filbert$^{8}$
L.~Fortson$^{9}$
A.~Furniss$^{7,10}$
V.~Guarino$^{11}$
W.~Hanlon$^{2}$
O.~Hervet$^{7}$
J.~Holder$^{12}$
M.~Ionica$^{13}$
W.~Jin$^{14}$
D.~Kieda$^{8}$
S.~Loporchio$^{3,4}$
M.~R.~Martin$^{8}$
R.~Mukherjee$^{15}$
N.~Otte$^{16}$
F.~R.~Pantaleo$^{3,4}$
R.~Paoletti$^{17,18}$
L.~Riitano$^{5}$
L.~Saha$^{2}$
O.~Salviano~Neto$^{5}$
H.~Salzmann$^{7}$
F.~Schiavone$^{4}$
S. ~Tandon$^{15}$
J.~Vandenbroucke$^{5}$
D.~A.~Williams$^{7}$
V.~V.~Vassiliev$^{14}$

\vskip1cm 

$^{1}$INFN Sezione di Napoli, 80126 Napoli, Italy,
$^{2}$Center for Astrophysics | Harvard \& Smithsonian, Cambridge, MA 02138, USA,
$^{3}$Dipartimento Interateneo di Fisica dell’Universit\`a e del Politecnico di Bari, 70125 Bari, Italy
$^{4}$INFN Sezione di Bari, 70125 Bari, Italy
$^{5}$Department of Physics and Wisconsin IceCube Particle Astrophysics Center, University of Wisconsin, Madison, WI 53706, USA
$^{6}$Department of Physics, Washington University, St. Louis, MO 63130, USA
$^{7}$Santa Cruz Institute for Particle Physics and Department of Physics, University of California, Santa Cruz, CA 95064, USA
$^{8}$Department of Physics and Astronomy, University of Utah, Salt Lake City, UT 84112, USA
$^{9}$School of Physics and Astronomy, University of Minnesota, Minneapolis, MN 55455, USA
$^{10}$Department of Physics, California State University - East Bay, Hayward, CA 94542, USA
$^{11}$Argonne National Laboratory, Argonne, IL 60439, USA
$^{12}$Department of Physics and Astronomy and the Bartol Research Institute, University of Delaware, Newark, DE 19716, USA
$^{13}$INFN Sezione di Perugia, 06123 Perugia, Italy
$^{14}$Department of Physics and Astronomy, University of California, Los Angeles, CA 90095, USA
$^{15}$Department of Physics and Astronomy, Barnard College, Columbia University, NY 10027, USA
$^{16}$School of Physics \& Center for Relativistic Astrophysics, Georgia Institute of Technology, Atlanta, GA 30332-0430, USA
$^{17}$Dipartimento di Scienze Fisiche, della Terra e dell'Ambiente, Universit\`a degli Studi di Siena, 53100 Siena, Italy
$^{18}$INFN Sezione di Pisa, 56127 Pisa, Italy

\end{document}